# SEMI-ANALYTICAL SPECTRAL FRAMEWORK FOR LONG FREE–FREE TIMOSHENKO BEAMS ON ELASTIC FOUNDATION UNDER TRANSVERSE GROUND VIBRATION

**GERSENA BANUSHI**[*]

[*] Senior Research Engineer | Independent Researcher
California, USA
e-mail: gersena.b@gmail.com

**Summary.** Efficient characterization of the vibration spectrum of long Timoshenko beams on elastic foundations is computationally challenging because of increasing modal density and the numerical instability associated with conventional exponentially growing modal terms. This study investigates the spectral characteristics and dynamic response of free-free Timoshenko beams on elastic foundation using the semi-analytical framework introduced and validated in [1]. A key computational innovation of this framework is the bounded exponential basis, which prevents numerical overflow and enables stable eigenfrequency extraction even for very long systems. The governing differential equation leads to three transition frequencies that partition the vibration spectrum into spectral regions defined by different types of characteristic roots and the corresponding modal shapes. The spectral analysis reveals a pronounced concentration of eigenfrequencies within the second spectral region, where the number of modes grows asymptotically linearly with system length and at a substantially higher rate than in adjacent frequency intervals. This reveals a modal-clustering behavior that has not previously been reported for Timoshenko beams on elastic foundations. The modal shapes also exhibit distinct nodal behavior: within the third spectral region, the number of nodes increases linearly with the mode number, independently of system length, whereas within the second spectral region it generally decreases, reaching zero for the rigid-body mode. Forced-vibration analyses under transverse base motion show that these spectral characteristics influence modal participation and resonance behavior. The results provide a numerically stable and physically interpretable spectral characterization of long Timoshenko beams on elastic foundations and offer new insights into the mechanisms governing modal clustering and dynamic amplification.

## 1 INTRODUCTION

Beam-like structural systems interacting with elastic media are common in various engineering applications, including buried infrastructure systems such as pipelines and tunnels, railway tracks, piles, and machine-tool components [1–3]. They are frequently modeled as Timoshenko beams supported along their length with appropriate end restraints, accounting for the effects of system mass, shear deformation, rotary inertia, and support flexibility on dynamic response. Efficient and accurate evaluation of their structural performance is essential for implementation in engineering design tools, including uncertainty quantification, fragility and sensitivity analyses, and decision-oriented assessment [4].

Such analyses are particularly challenging for free-free boundary conditions and long systems, requiring accurate representation of both rigid-body motion and elastic vibration [1,5]. Moreover, modal density increases with beam length [1,6,7] and foundation stiffness [1,2,6], requiring a greater number of modes and finer frequency resolution to accurately extract the natural frequencies and reconstruct the dynamic response. This is especially difficult for long free-free beams because of the numerical instability and overflow problems associated with the conventional hyperbolic or exponentially growing terms in the higher-mode shape functions [8,9]. Consequently, the evolution of modal density and nodal characteristics across the distinct spectral regions of long free-free Timoshenko beams on elastic foundations remains insufficiently characterized.

To investigate the spectral characteristics and dynamic response of straight free-free Timoshenko beams on elastic foundation under transverse base motion, this study uses the semi-analytical framework introduced and validated in [1]. A key computational innovation of this framework is the bounded exponential basis, which prevents numerical overflow associated with conventional exponentially growing modal terms and enables stable eigenfrequency extraction even for very long systems. The Fourier method of variable separation reduces the governing equation to a biquadratic characteristic equation, yielding three transition frequencies that partition the vibration spectrum into spectral regions characterised by different types of roots and corresponding modal shapes. Using the bounded modal basis, the present study further examines the evolution of modal density and nodal behavior across the spectral regions as system length increases. This analysis identifies previously unreported modal-clustering behavior in long Timoshenko beams on elastic foundations and relates these spectral characteristics to dynamic response under transverse base motion.

## 2 MODAL FORMULATION AND SPECTRAL PARTITIONING

This section describes the adopted semi-analytical formulation introduced in [1], used to analyse the spectral characteristics and dynamic response of straight free-free Timoshenko beams on elastic foundations under transverse base motion. First, the governing equation of motion is reduced to a biquadratic characteristic equation using the Fourier method of variable separation, yielding three transition frequencies that partition the vibration spectrum into distinct oscillatory regimes. Subsequently, the natural frequencies and associated mode shapes are determined for the entire spectrum under free-free boundary conditions, using the bounded exponential basis to prevent numerical overflow in long systems.

### 2.1 Governing equation and transition frequencies

The partial differential equation (PDE) governing the vibration of the Timoshenko beam on elastic foundation (Figure 1a) is obtained considering the translational and rotational equilibrium of a differential beam element subjected to transverse base motion (Figure 1b):

$$
\begin{aligned}
& EJ \frac{\partial^4 y}{\partial x^4} - m_l r^2 \left( 1 + \frac{E}{kG} \right) \frac{\partial^4 y}{\partial x^2 \partial t^2} + m_l \frac{\partial^2 y}{\partial t^2} + \frac{m_l^2 r^2}{kGA_b} \frac{\partial^4 y}{\partial t^4} + k_l \left( y - \frac{EJ}{kGA_b} \frac{\partial^2 y}{\partial x^2} + \frac{m_l r^2}{kGA_b} \frac{\partial^2 y}{\partial t^2} \right) = \\
& = k_l \left( y_G - \frac{EJ}{kGA_b} \frac{\partial^2 y_G}{\partial x^2} + \frac{m_l r^2}{kGA_b} \frac{\partial^2 y_G}{\partial t^2} \right)
\end{aligned}
\tag{1}
$$

where $m_l$ is the linear mass of the beam per unit length, $EJ$ is the beam flexural rigidity, $G$ is the modulus of rigidity, $A_b$ is the cross sectional area, $r = \sqrt{J/A_b}$ is the radius of gyration of the beam cross section and $k$ is a constant that depends on the cross-sectional shape and accounts for the nonuniform distribution of shear stress across the section, and $k_l$ is the rigidity of the lateral soil-structure interaction, $y_G$ is the transient ground displacement (Figure 1b).

Using the Fourier method of variable separation, the beam displacement response $y(x,t)$ is obtained as a linear combination of the displacements of all vibration modes $y_n(x,t) = \phi_n(x)q_n(t)$, where $q_n(t)$ and $\phi_n(x)$ are the modal coordinate and modal shape corresponding to the $n$-th natural vibration frequency $\omega_n$, respectively.

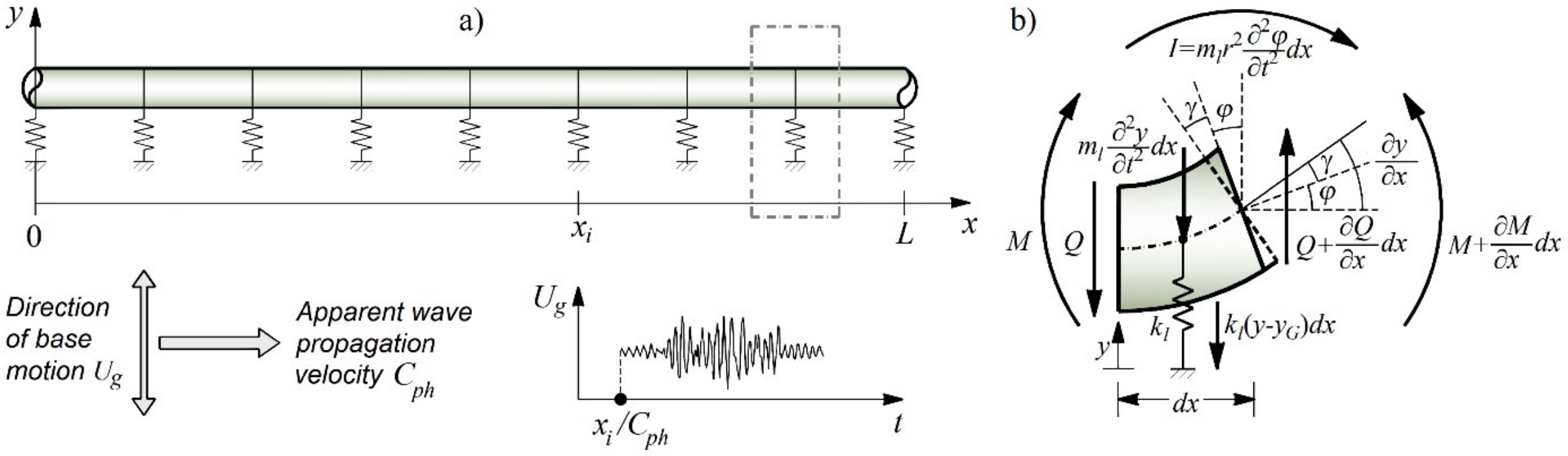

**Figure 1**: Schematic representation of the a) Timoshenko beam on elastic foundation under transverse base motion $U_g$ with a time shift at axial distance $x_i$ equal to $x_i/C_{ph}$; b) translational and rotational equilibrium of a differential beam element.

The resulting ordinary differential equation (ODE) governing the modal shape function $\phi_n(x)$ is a fourth-order ODE whose coefficients are polynomial functions of the eigenfrequency $\omega_n$:

$$
A\phi_n^{IV}(x) + B(\omega_n)\phi_n^{II}(x) + C(\omega_n)\phi_n(x) = 0 \tag{2}
$$

where:

$$
A = \frac{EJ}{m_l} \tag{3.1}
$$

$$
B(\omega_n) = r^2 \left[ \omega_n^2 \left( 1 + \frac{E}{kG} \right) - \frac{k_l}{m_l} \frac{E}{kG} \right] \tag{3.2}
$$

$$
C(\omega_n) = \frac{m_l r^2}{kGA} \left( \omega_n^2 - \frac{k_l}{m_l} \right) \left( \omega_n^2 - \frac{kGA}{m_l r^2} \right) \tag{3.3}
$$

The characteristic equation associated with Eq. (2) is the biquadratic equation:

$$A\lambda^4 + B(\omega_n)\lambda^2 + C(\omega_n) = 0 \tag{4}$$

The roots of the characteristic equation associated with Eq. (2) are:

$$\lambda_{1/2}^2 = \frac{-B(\omega_n) \pm \sqrt{\Delta(\omega_n)}}{2A} \tag{5}$$

where $\Delta(\omega_n)$ is the discriminant of the biquadratic Eq. (4):

$$\Delta(\omega_n) = [B(\omega_n)]^2 - 4AC(\omega_n) \tag{6}$$

The nature of the roots, $\lambda$, varies across the three transition frequencies $\tilde{\omega}_i$, which correspond to the zeros of the discriminant $\Delta(\omega_n)$ in Eq. (6), and of the term $C(\omega_n)$ in Eq.(3.3):

$$\begin{aligned} &\Delta(\omega_n) = 0 \Rightarrow \tilde{\omega}_1^2 = \frac{k_l}{m_l}\Omega\left(\frac{E}{kG}, \frac{EJ}{k_l r^4}\right) \\ &C(\omega_n) = 0 \Rightarrow \tilde{\omega}_2^2 = \frac{k_l}{m_l}, \quad \tilde{\omega}_3^2 = \frac{kGA_b}{m_l r^2} \end{aligned} \tag{7}$$

The transition frequency, $\tilde{\omega}_3$, in Eq. (7) corresponds to the classical cut-off frequency of a Timoshenko beam with a vanishing Winkler foundation ($k_l = 0$), and is governed by the effects of shear deformation and rotary inertia [10,11]. The presence of an elastic foundation introduces an additional transition frequency, $\tilde{\omega}_2$, whereas a further transition frequency, $\tilde{\omega}_1$, arises from the coupled influence of shear deformation, rotary inertia, and the relative flexibility of the beam with respect to the elastic foundation ($EJ/k_l$). This relative flexibility is large for beams resting on soft foundations ($EJ/(k_l r^4) >> 1$), and $\tilde{\omega}_1$ asymptotically approaches $\tilde{\omega}_2$ (i.e. $\Delta\tilde{\omega}_{12} = \tilde{\omega}_2 - \tilde{\omega}_1 \rightarrow 0$), while the transition frequencies retain the ordering $\tilde{\omega}_1 < \tilde{\omega}_2 < \tilde{\omega}_3$ [1].

The transition frequencies $\tilde{\omega}_i$ (Eq. 7) define the range of the vibration spectrum where the roots ($\lambda_{1/2}^2$) of the characteristic equation exhibit distinct behavior: (*i*) complex conjugates for $\omega_n < \tilde{\omega}_1$; (*ii*) purely imaginary roots ($\lambda_{1/2}^2 < 0$) for $\tilde{\omega}_1 < \omega_n < \tilde{\omega}_2 \vee \omega_n > \tilde{\omega}_3$; (*iii*) one couple of real ($\lambda_1^2 > 0$) and one couple of purely imaginary roots ($\lambda_2^2 < 0$) for $\tilde{\omega}_2 < \omega_n < \tilde{\omega}_3$. This influences the oscillatory characteristic of the modal shapes $\phi_n(x)$, as described in the following section.

## 2.2 Stable modal basis and eigenfrequency extraction

This section highlights the computational significance of the bounded exponential representation introduced in [1], showing how it prevents numerical overflow associated with exponentially growing modal terms and enables stable eigenfrequency extraction for very long free-free Timoshenko beams.

The solutions of the fourth-order ordinary differential equation Eq. (2) have the form of exponential functions $e^{\lambda x}$, where, in general, $\lambda \in C$. If the real part of an eigenvalue is positive ($\text{Re}(\lambda) = \alpha > 0$), the corresponding exponential term grows without bound as the system length increases ($L \to \infty$), leading to numerical overflow. To overcome this problem, the growing exponential basis is scaled using the bounded representation $e^{\alpha(x-L)}$, following the approach introduced in [1]. For $0 \le x \le L$, this function remains bounded within the interval $0 < e^{\alpha(x-L)} \le 1$, thereby preserving numerical stability even for very long systems.

Table 1 summarizes the general solutions of Eq. (2), representing the modal shapes within each region of the frequency spectrum delimited by the transition frequencies ($\tilde{\omega}_i$).

These solutions contain the real positive eigenvalue parameters $\alpha$ and $\beta$, together with four unknown constants represented by the vector $X = [C_1, C_2, C_3, C_4]^T$. Application of the four end boundary conditions yields the homogeneous system of linear algebraic equations for each region of the frequency spectrum:

$$A(\omega_n) X = 0 \tag{8}$$

Nontrivial modal solutions ($X \neq 0$) exist only when the coefficient matrix $\mathbf{A}(\omega_n)$ is singular. Therefore, the eigenfrequencies $\omega_n$ are obtained from:

$$\det A(\omega_n) = 0 \tag{9}$$

**Table 1**: Modal shapes $\phi_n(x)$ for each region of the spectrum defined by the transition frequencies $\tilde{\omega}_i$, expressed using the bounded modal basis introduced in [1].

| **Frequency** | **Modal shape $\phi_n(x)$** | **Eigenvalues $\lambda$** |
| --- | --- | --- |
| $\omega_n < \tilde{\omega}_1$ | $\phi_n(x) = e^{-\alpha x}(C_1 \sin \beta x + C_2 \cos \beta x) + e^{\alpha(x-L)}(C_3 \sin \beta x + C_4 \cos \beta x)$ | $\lambda = \pm\alpha \pm \beta i$ |
| $\omega_n = \tilde{\omega}_1$ | $\phi_n(x) = C_1 \sin \beta x + C_2 \cos \beta x + x(C_3 \sin \beta x + C_4 \cos \beta x)$ | $\lambda_1^2 = \lambda_2^2 = -\beta^2$ |
| $\tilde{\omega}_1 < \omega_n < \tilde{\omega}_2$ <br> $\vee\ \omega_n > \tilde{\omega}_3$ | $\phi_n(x) = C_1 \sin \beta_1 x + C_2 \cos \beta_1 x + C_3 \sin \beta_2 x + C_4 \cos \beta_2 x$ | $\lambda_1^2 = -\beta_1^2$ <br> $\lambda_2^2 = -\beta_2^2$ |
| $\omega_n = \tilde{\omega}_2$ <br> $\vee\ \omega_n = \tilde{\omega}_3$ | $\phi_n(x) = C_1 + C_2 x + C_3 \sin \beta x + C_4 \cos \beta x$ | $\lambda_1^2 = 0$ <br> $\lambda_2^2 = -\beta^2$ |
| $\tilde{\omega}_2 < \omega_n < \tilde{\omega}_3$ | $\phi_n(x) = C_1 e^{\alpha(x-L)} + C_2 e^{-\alpha x} + C_3 \sin \beta x + C_4 \cos \beta x$ | $\lambda_1^2 = \alpha^2$ <br> $\lambda_2^2 = -\beta^2$ |

## 3 DYNAMIC RESPONSE OF TIMOSHENKO BEAMS ON ELASTIC FOUNDATION

This section examines the spectral and dynamic response of free-free Timoshenko beams on elastic foundation using the semi-analytical framework introduced in [1]. The buried-pipeline case study is first summarized to define the structural and foundation parameters considered in the analysis. The free vibration is then investigated to characterize the frequency spectrum, modal-density growth, and modal-clustering behavior as functions of system length. Finally, the forced vibration under transverse base motion is examined to assess the influence of these spectral characteristics on the dynamic response.

## 3.1 Case study

To investigate the dynamic behavior of a Timoshenko beam on elastic foundation, we consider the case study of a straight steel pipeline of varying length buried in medium-dense sand (Figure 1a). The system configuration, corresponding finite-element model, and numerical validation procedure are described in detail in [1]. For completeness, Table 2 summarizes the system parameters considered in the present analysis.

**Table 2**: Structure-foundation system parameters [1].

| Parameter | Value | Units |
| --- | --- | --- |
| Pipeline diameter, $D$ | 1.067 | m |
| Pipeline wall thickness, $t$ | 0.0079 | m |
| Pipeline burial depth, $H$ | 1.65 | m |
| Soil unit weight, $\gamma$ | 16.9 | $kN/m^3$ |
| Soil friction angle, $\phi_s$ | 30 | ° |
| Lateral soil reaction per unit pipe length, $p_u$ | 136.522 | kN/m |
| Lateral soil-spring maximum elastic deformation, $y_u$ | 10.91 | cm |
| Lateral soil-spring stiffness, $k_l = 2p_u/y_u$ | 2.503 | MPa |
| Steel elastic modulus, $E$ | 210 | GPa |
| Steel Poisson’s ratio, $\nu$ | 0.3 | |
| Elastic shear modulus, $G = 0.5E/(1 + \nu)$ | 80.77 | GPa |
| Beam shear coefficient, $k$ | 0.53 | |
| Pipeline cross-sectional area, $A_b$ | 0.026 | $m^2$ |
| Beam second moment of inertia, $J$ | 0.0037 | $m^4$ |
| Radius of gyration of the beam cross section, $r$ | 0.374 | m |
| Steel density, $\rho_s$ | 7860.35 | $kg/m^3$ |
| Water density, $\rho_w$ | 1000.00 | $kg/m^3$ |
| Linear mass of the unfilled pipeline, $m_l$ | 207.56 | kg/m |
| Linear mass of the filled water pipeline, $m_{lw}$ | 1074.99 | kg/m |

## 3.2 Free vibration

Figure 2 illustrates the normalized frequency spectrum for the first 100 modes, highlighting the number of modes for each part of the spectrum. The first spectral region ($\omega_n \leq \tilde{\omega}_1$) contains one mode for the shorter beam ($L = 100$ m) and two modes for the longer beams, whose eigenfrequencies approach each other ($\omega_2 - \omega_1 \rightarrow 0$) as the system length increases ($L \rightarrow \infty$). Beyond the first spectral region ($\omega_n > \tilde{\omega}_1$), the modal density increases with the beam length, resulting in a pronounced concentration of eigenfrequencies within the second spectral region ($\tilde{\omega}_1 < \omega_n \leq \tilde{\omega}_2$), followed by decreasing modal density at higher frequencies ($\omega_n > \tilde{\omega}_2$). In particular, the second transition frequency ($\tilde{\omega}_2$) belongs to the frequency spectrum and corresponds to a rigid body mode resulting from the assumed free-free boundary conditions.

The shape functions of the lower vibration modes for the first, second, and third spectral regions are illustrated in Figure 3, based on the implemented semi-analytical formulation and finite element modal analysis, which show excellent agreement.

The number of nodes ($m$) of the eigenmodes ($\phi_n(x)$) increases linearly with the mode number ($n$) within the third spectral region ($\tilde{\omega}_2 < \omega_n \leq \tilde{\omega}_3$), following $m = n - 1$, independently of the system length, as shown in Figure 4. Conversely, within the second spectral region ($\tilde{\omega}_1 < \omega_n \leq \tilde{\omega}_2$), the number of nodes tends to decrease for most modes, reaching zero for the rigid body mode. This distinct nodal behavior can be associated with the presence of a single oscillatory eigenvalue parameter ($\beta$) in the third spectral region, compared with two oscillatory eigenvalue parameters ($\beta_1$) and ($\beta_2$) in the second spectral region (Table 1).

Figure 5 quantifies the local concentration of eigenfrequencies around the first two transition frequencies by comparing the number of modes ($N_i$) for increasing system length ($L$) within three adjacent frequency intervals of bandwidth $\Delta\tilde{\omega}_{12} = \tilde{\omega}_2 - \tilde{\omega}_1$: (i) $\tilde{\omega}_1 - \Delta\tilde{\omega}_{12} < \omega_n \leq \tilde{\omega}_1$, (ii) $\tilde{\omega}_1 < \omega_n \leq \tilde{\omega}_2$, and (iii) $\tilde{\omega}_2 < \omega_n \leq \tilde{\omega}_2 + \Delta\tilde{\omega}_{12}$.

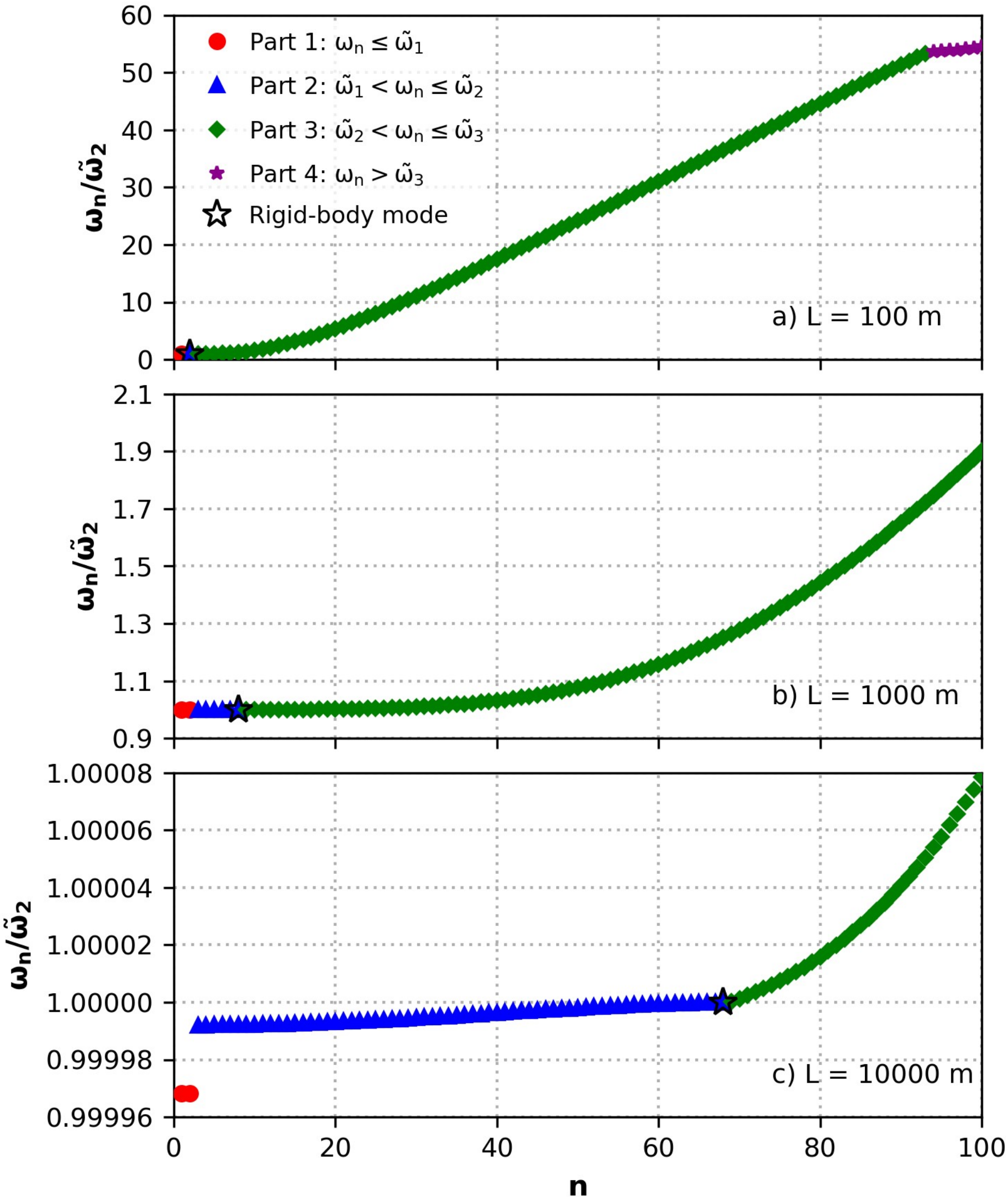

**Figure 2**: Normalized frequency spectrum ($\omega_n/\tilde{\omega}_2$) versus the mode number ($n \leq 100$) for different beam lengths: a) $L$ = 100 m; b) $L$ = 1000 m; c) $L$ = 10000 m.

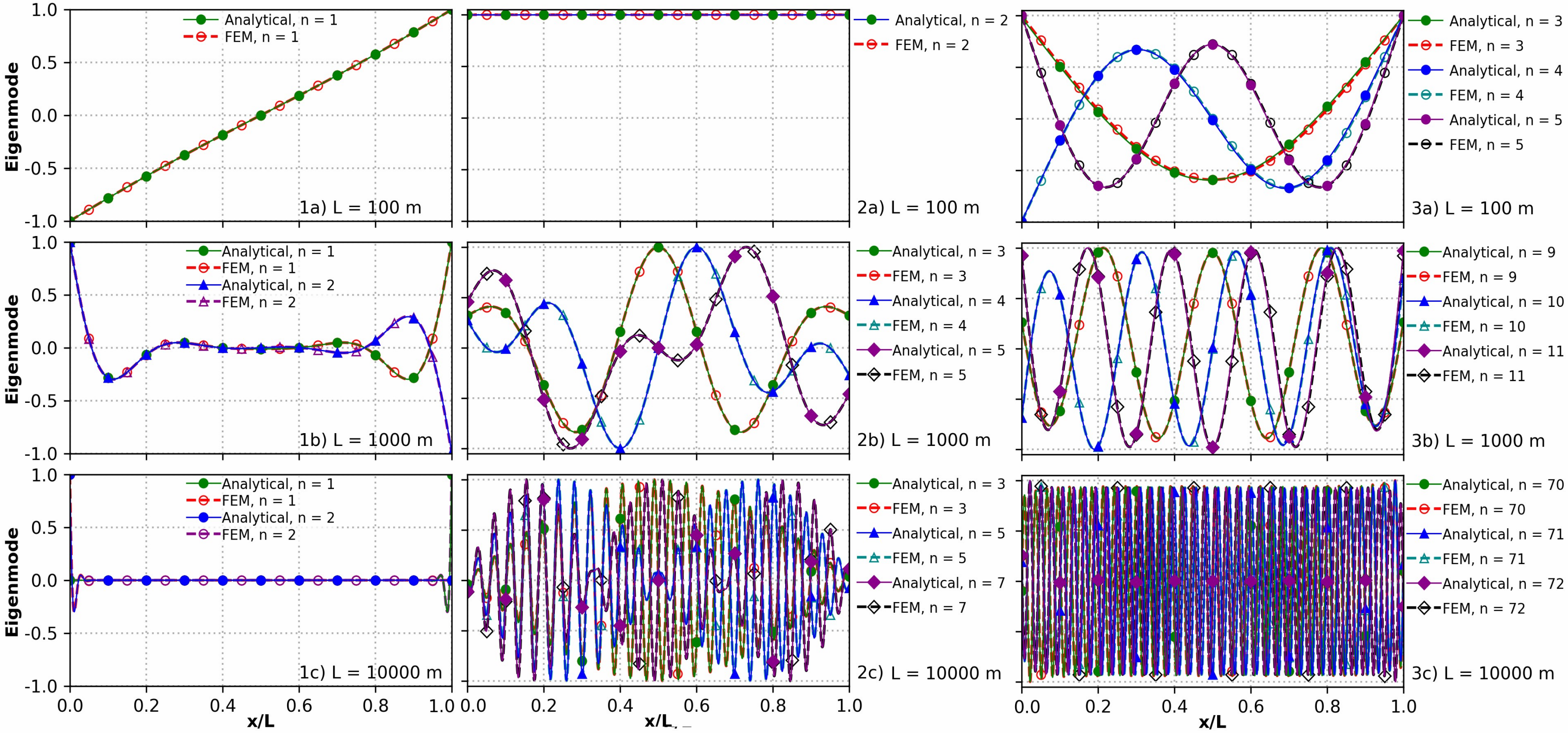

**Figure 3:** Shape functions of the lower vibration modes for the different spectral regions $i$ ($i = 1$: $\omega_n \leq \tilde{\omega}_1$; $i = 2$: $\tilde{\omega}_1 < \omega_n \leq \tilde{\omega}_2$; $i = 3$: $\tilde{\omega}_2 < \omega_n \leq \tilde{\omega}_3$) and various system lengths $L$: $i$a) $L = 100$ m; $i$b) $L = 1000$ m; $i$c) $L = 10000$ m.

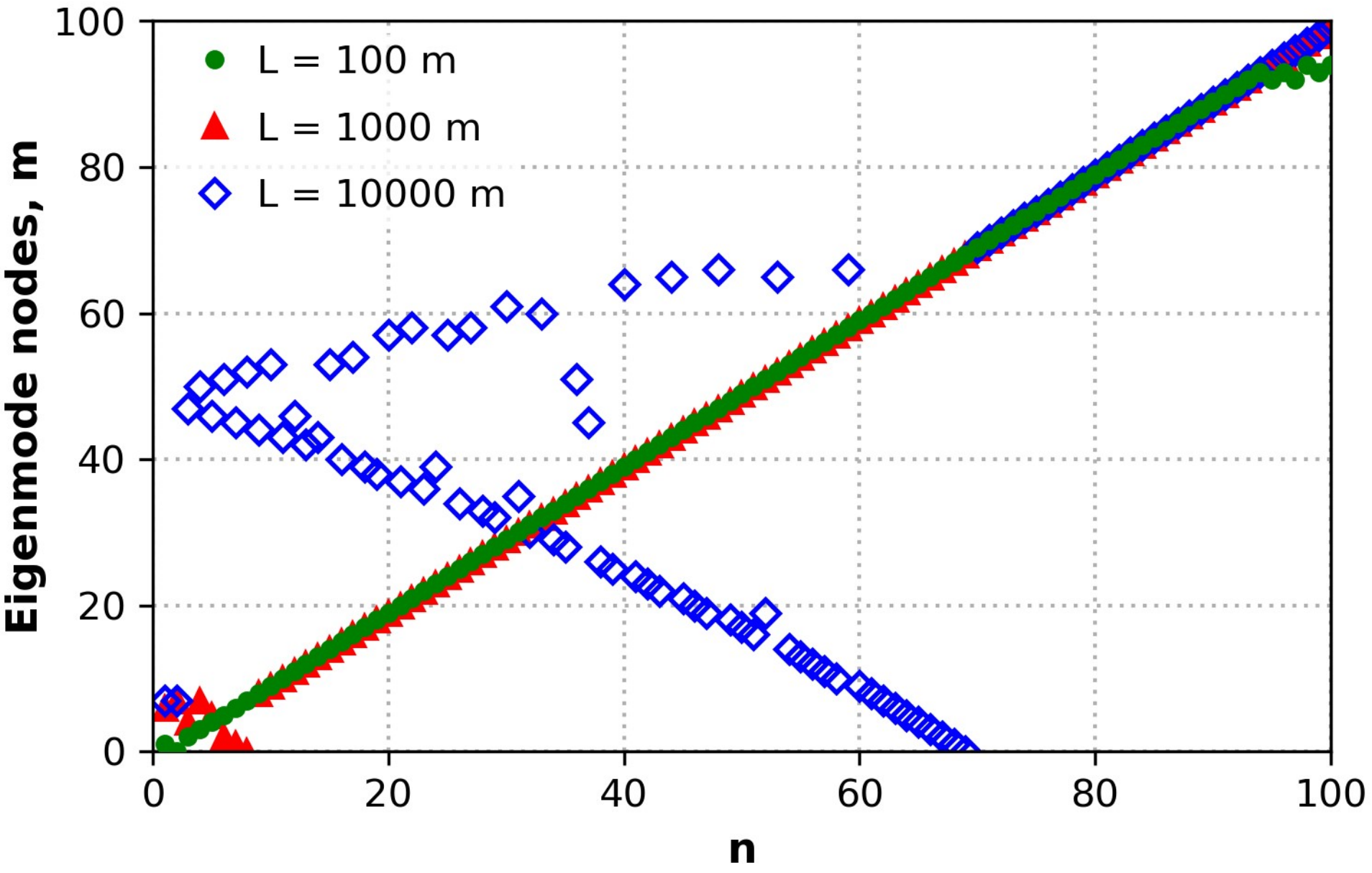

**Figure 4**: Number of nodes ($m$) for the first 100 eigenmodes ($n \leq 100$), considering different beam lengths, exhibiting linear growth within the third spectral region ($\tilde{\omega}_2 < \omega_n \leq \tilde{\omega}_3$): $m = n - 1$.

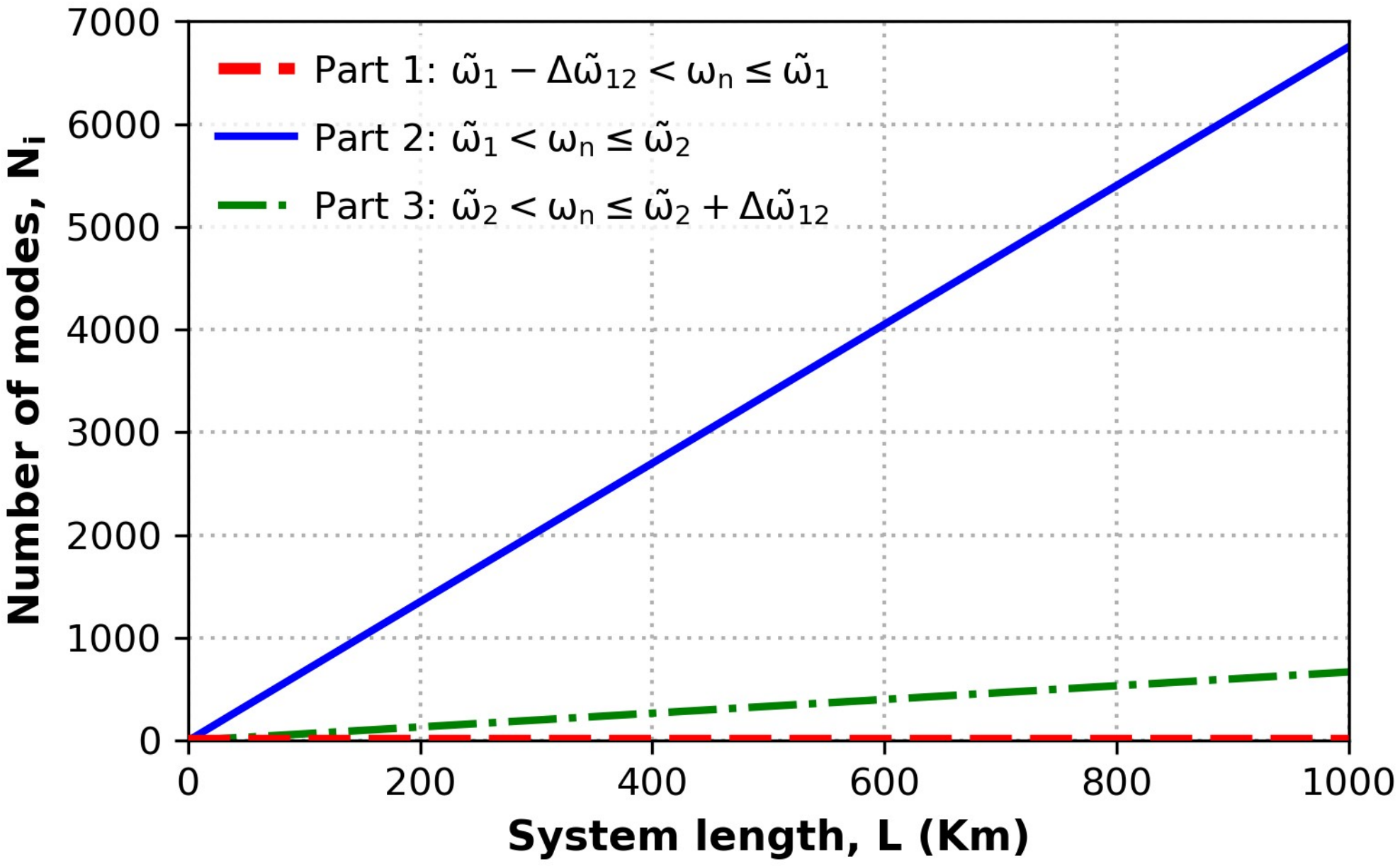

**Figure 5**: Number of modes $N_i$ versus the system length $L$ for three adjacent frequency intervals of bandwidth $\Delta\tilde{\omega}_{12} = \tilde{\omega}_2 - \tilde{\omega}_1$ across the first two transition frequencies $\tilde{\omega}_1$ and $\tilde{\omega}_2$, highlighting the asymptotically linear modal-density growth within the second and third spectral intervals, with the second interval exhibiting a significantly greater growth rate than the third ($N_2/N_3 \approx 10$).

The number of modes within the second ($N_2$) and third ($N_3$) spectral intervals grows asymptotically linearly with system length ($L \rightarrow \infty$), with the second interval exhibiting a modal-density growth approximately 10 times greater than that of the third interval ($N_2/N_3 \approx$

10) for the considered configuration. Therefore, the significantly larger value of $N_2$ relative to $N_1$ and $N_3$ provides a direct quantitative measure of modal clustering within the second spectral region ($\tilde{\omega}_1 < \omega_n \leq \tilde{\omega}_2$), as shown in Figure 5.

This form of modal clustering has not, to the author’s knowledge, been previously identified for Timoshenko beams on elastic foundations. Related behavior has, however, been observed for fully embedded Euler-Bernoulli beams, for which all modes were found to progressively cluster at sufficiently large beam lengths [7] and high foundation stiffness values [2].

The bounded formulation of the modal shapes (Table 1), introduced in [1], enables robust computation of the frequency spectrum for long Timoshenko beams on elastic foundations, including the evaluation of modal-density growth and the identification of previously unreported modal clustering.

## 3.3 Forced vibration

This section summarizes frequency-response analysis results obtained in [1] using the developed semi-analytical model and relates these results to the spectral analysis conducted in the present study. The formulation was applied to the same case study considered here for comparison (Table 2), involving a buried water pipeline subjected to transient ground vibration under different operating conditions and system lengths.

The input ground motion ($U_g(x,t)$) is modeled as a sinusoidal shear wave with amplitude ($U_{g,max}$), angular frequency ($\omega_g$), and apparent wave propagation velocity ($C_{ph} = 2000$ m/s). The excitation is applied for 15 displacement cycles over the 0-20 Hz frequency range, considering the influence of loading cycles on dynamic amplification [1].

Table 3 summarizes the maximum dynamic amplification ($U_{p,max}/U_{g,max}$), corresponding resonance frequency, total number of modes ($N = N_1 + N_2$) within the lower-frequency range ($\omega_n \leq \tilde{\omega}_2$), and mode number ($n$) excited at resonance for unfilled and filled water pipelines under different foundation stiffness values ($k_l$) and system lengths ($L$).

The maximum dynamic amplification ($U_{p,max}/U_{g,max}$) occurs as the forcing frequency approaches the second transition frequency ($\omega(U_{p,max})/\tilde{\omega}_2 \approx 1$), which is close to the fundamental natural frequency ($\omega_1$) for the investigated configurations.

While the modal density increases with system length ($L$) and foundation stiffness ($k_l$), it is independent of the linear mass ($m_l$), as shown by the identical number of modes in the lower-frequency range for the filled and unfilled pipelines at $k_l = 2.5$ MPa (Table 3).

Moreover, the mode ($n$) excited at resonance tends to exhibit a spatial wavelength comparable to that of the input ground motion. Accordingly, for the configurations in which the resonant mode lies within the third spectral region ($n = m + 1 > N = N_1 + N_2$), the mode number approximately follows $n \cong L\tilde{\omega}_2/(\pi C_{ph}) + 1$. Conversely, the lower modal density associated with smaller foundation stiffness leads to fewer modes contributing to dynamic amplification and, consequently, to a narrower and lower resonance bandwidth [1].

**Table 3**: Maximum dynamic amplification $U_{p,max}/U_{g,max}$ and corresponding resonance frequency from the frequency response analysis, considering various system lengths and operating conditions, characterized by the transition frequencies $\tilde{\omega}_i$, the mode number $n$ excited at resonance, and the total number of modes within the first two spectral regions $N = N_1 + N_2$, representing the modal density in the low-frequency range ($\omega_n \leq \tilde{\omega}_2$) [1].

| | $m_l$ (kg/m) | $k_l$ (KPa) | $\tilde{\omega}_2$ (rad/s) | $\frac{\tilde{\omega}_1}{\tilde{\omega}_2}$ | $\frac{\tilde{\omega}_3}{\tilde{\omega}_2}$ | $L$ (m) | $\frac{U_{p,\max}}{U_{g,\max}}$ | $\frac{\omega(U_{p,\max})}{\tilde{\omega}_2}$ | $N_1$ <br> $\omega_n \leq \tilde{\omega}_1$ | $N_2$ <br> $\tilde{\omega}_1 < \omega_n \leq \tilde{\omega}_2$ | $N = N_1 + N_2$ <br> $\omega_n \leq \tilde{\omega}_2$ | $n$ |
|---|---|---|---|---|---|---|---|---|---|---|---|---|
| Unfilled water pipeline | 207.56 | 2503 | 109.8130 | ≈1 | 53.6 | 100 | 65.68 | 0.9988 | 1 | 1 | 2 | 3 |
| | | | | | | 1000 | 67.87 | 0.9995 | 2 | 6 | 8 | 19 |
| | | | | | | 10000 | 76.52 | 0.9979 | 2 | 67 | 69 | 176 |
| Filled water pipeline | 1074.99 | 2503 | 48.2529 | ≈1 | 53.6 | 100 | 51.60 | 0.9989 | 1 | 1 | 2 | 3 |
| | | | | | | 1000 | 49.98 | 0.9989 | 2 | 6 | 8 | 9 |
| | | | | | | 10000 | 50.86 | 0.9989 | 2 | 67 | 69 | 78 |
| Filled water pipeline | 1074.99 | 501 | 21.5794 | ≈1 | 119.9 | 100 | 48.06 | 0.9991 | 1 | 1 | 2 | 1 |
| | | | | | | 1000 | 49.53 | 0.9982 | 2 | 3 | 5 | 4 |
| | | | | | | 10000 | 51.56 | 0.9991 | 2 | 30 | 32 | 36 |
| Filled water pipeline | 1074.99 | 11 | 3.1457 | ≈1 | 822.8 | 100 | 47.22 | 0.9982 | 1 | 1 | 2 | 2 |
| | | | | | | 1000 | 47.62 | 0.9982 | 1 | 1 | 2 | 1 |
| | | | | | | 10000 | 49.00 | 0.9982 | 2 | 4 | 6 | 7 |

## 4 CONCLUSIONS

This study investigated the spectral characteristics and dynamic response of free-free Timoshenko beams on elastic foundation using the semi-analytical framework introduced and validated in [1]. The analysis highlights the importance of the three transition frequencies, $\tilde{\omega}_1$, $\tilde{\omega}_2$, and $\tilde{\omega}_3$, which partition the vibration spectrum into regions characterized by different types of characteristic roots and corresponding modal shapes.

The bounded exponential basis introduced in [1] prevents numerical overflow associated with conventional exponentially growing modal terms and enables stable eigenfrequency extraction and modal analysis even for very long systems. This solution allows the evolution of the frequency spectrum and modal density to be efficiently evaluated over large length scales that would otherwise lead to numerical instability.

The spectral analysis reveals that the numbers of modes $N_2$ and $N_3$, evaluated over adjacent equal-bandwidth intervals $\Delta\tilde{\omega}_{12} = \tilde{\omega}_2 - \tilde{\omega}_1$ in the second and third spectral regions, grow asymptotically linearly with system length, with $N_2/N_3 \approx 10$, indicating pronounced modal clustering. This modal-clustering behavior has not previously been reported for Timoshenko beams on elastic foundations.

The modal shapes also exhibit distinct nodal behavior across the spectral regions. Within the third spectral region ($\tilde{\omega}_2 < \omega_n \leq \tilde{\omega}_3$), the number of nodes increases linearly with the mode number, independently of system length. Conversely, within the second spectral region, the number of nodes generally decreases, reaching zero for the rigid-body mode.

Interpreted through the present spectral analysis, the frequency-response results from [1] show that dynamic amplification is governed by the proximity of the excitation frequency to the fundamental natural frequency, while modal density influences modal participation and resonance behavior. The resonant mode also tends to exhibit a spatial wavelength comparable to that of the input ground motion, directly connecting the spectral and forced-vibration characteristics of the system. The analysis further indicates that modal density increases with system length ($L$) and foundation stiffness ($k_l$), while remaining independent of the linear mass ($m_l$).

Overall, the present work extends the framework developed in [1] by highlighting the computational importance of the bounded exponential basis and revealing new spectral properties of long Timoshenko beams on elastic foundations, including nodal evolution, modal-density growth, and modal clustering. The results provide a numerically stable and physically interpretable spectral characterization of these systems and clarify the mechanisms governing modal clustering and dynamic amplification.